\documentclass[aps,prl,reprint,amsmath,amssymb]{revtex4-2}
\usepackage{amsthm,bbm,mathtools,xcolor}
\definecolor{Bittersweet}{HTML}{C04F17}
\usepackage[bookmarksnumbered,colorlinks,plainpages,linktocpage]{hyperref}
\definecolor{Darkgreen}{rgb}{0,0.4,0}
\hypersetup{%
    pdfborder = {0 0 0},
    colorlinks,
    citecolor=blue,
    filecolor=Darkgreen,
    linkcolor=Bittersweet,
    urlcolor=blue}
\newcommand{\ket}[1]{\lvert#1\rangle}
\newcommand{\bra}[1]{\langle#1\rvert}
\begin{document}
\hyphenpenalty=10000
\exhyphenpenalty=10000
\sloppy
\title{Comment on ``\texorpdfstring{$L$}{L} Entropy: A New Genuine Multipartite Entanglement Measure''}
\author{Masoud Gharahi}
\email{masoud.gharahi@gmail.com}
\email[\protect\newline]{masoud.gharahighahi@uj.edu.pl}
\affiliation{Faculty of Physics, Astronomy and Applied Computer Science, Jagiellonian University, 30-348 Krak\'ow, Poland}
\begin{abstract}
Latent entropy ($L$ entropy) was proposed as a genuine multipartite entanglement measure that is monotone under local operations and classical communication (LOCC) on average [Phys.\ Rev.\ Lett.\ \textbf{136}, 080202 (2026)]. We show that it is not. A deterministic three-qutrit LOCC transformation strictly increases $L$ entropy and each of its bipartite factors. Average-increasing single-party measurements exist also for three, four, and five qubits, so the violations are neither small nor confined to three qubits. We identify the two steps of the published monotonicity proof that fail.
\end{abstract}
\maketitle
Basak, Malvimat, and Yoon~\cite{BMY26} state that latent entropy ($L$ entropy) satisfies all essential properties of a genuine multipartite entanglement measure, including monotonicity under local operations and classical communication (LOCC) on average (their condition~3). This property is what makes a quantity an entanglement measure~\cite{Vidal00}. We give a \emph{deterministic} three-qutrit LOCC transformation that strictly increases $L$ entropy and each of its bipartite factors, show that average-increasing measurements exist also for three, four, and five qubits, and identify the failing steps of the proof in Ref.~\cite{BMY26}.
In a later and longer study~\cite{BMY26PTEP}, the same authors noted that the canonical purification does not lift local operations, so that an analytic proof does not go through; numerically, they found apparent three-qubit violations for about 1\% of random states, of very small magnitude and sensitive to numerical precision, and none for four and five qubits. The counterexamples below are exact, of order $0.06$--$0.2$, deterministic in the qutrit case, and present for four and five qubits as well.

For a pure state of $n$ parties, Ref.~\cite{BMY26} defines
\begin{align}\label{eq:def}
\ell_{XY}&=\min\{2S(X),2S(Y)\}-S_R(X{:}Y),\nonumber\\
\ell_{n}&=\Bigl(\textstyle\prod_{i<j}\ell_{ij}\Bigr)^{2/[n(n-1)]},
\end{align}
with $S$ the base-two von Neumann entropy and $S_R(X{:}Y)=S(XX^*)$ the reflected entropy~\cite{DF21} in the canonical purification $\ket{\sqrt{\varrho_{XY}}}$; for $n=3$, $\ell_3=\ell_{ABC}=(\ell_{AB}\ell_{AC}\ell_{BC})^{1/3}$. Thus $S_R$ is the entropy of the spectrum of $MM^\dagger$, where $M_{(x,x'),(y,y')}=(\sqrt{\varrho_{XY}})_{xy,x'y'}$.

\emph{Three qutrits: protocol.} Consider
\begin{align}
\ket{\Psi}&=\tfrac{1}{\sqrt6}\textstyle\sum_{\pi\in\mathfrak S_3}\operatorname{sgn}(\pi)\ket{\pi(0)\pi(1)\pi(2)},\\
\ket{\phi}&=\tfrac{1}{2}(\ket{120}+\ket{201}-\ket{021}-\ket{210}).
\end{align}
Party $C$ measures $K_j=(\mathbb{I}_3-\ket j\bra j)/\sqrt2$, $j=0,1,2$, with $\sum_jK_j^\dagger{K}_j=\mathbb{I}_3$. As $\varrho_C(\Psi)=\mathbb{I}_3/3$, each outcome has probability $1/3$; outcome $j=2$ yields $\ket\phi$. For $j=0,1$, all parties apply the permutation $U_j$ exchanging $\ket j$ and $\ket2$; as $U_j^{\otimes3}\ket\Psi=-\ket\Psi$ and $U_jK_jU_j^\dagger=K_2$, the corrected branch is $\ket\phi$ up to a sign. Hence $\Psi\to\phi$ with certainty by one-way LOCC.

\emph{Three qutrits: evaluation.} Every pair of $\Psi$ has $\varrho_{XY}=P/3$, where $P=(\mathbb{I}-F)/2$ is the antisymmetric projector and $F$ the swap. Realignment maps $\mathbb{I}\mapsto\ket{I}\bra{I}$, with $\ket I=\sum_i\ket{ii}$, and $F$ to a permutation matrix $\tilde F$ fixing $\ket I$. Hence $M=(\ket I\bra I-\tilde F)/(2\sqrt3)$ and $MM^\dagger=(\mathbb{I}+\ket I\bra I)/12$, with spectrum $\{1/3,1/12\,(\times8)\}$. For $\phi$, with $Q_{ij}$ the projector onto $(\ket{ij}-\ket{ji})/\sqrt2$,
\begin{align}
\varrho_{AB}&=\tfrac{1}{2}(Q_{02}+Q_{12}),\nonumber\\
\varrho_{AC}&=\tfrac{1}{2}Q_{01}+\tfrac{1}{4}(\ket{20}\bra{20}+\ket{21}\bra{21}),
\end{align}
and $\varrho_{BC}$ follows by $A\leftrightarrow B$. Realignment gives $MM^\dagger$ spectra $\{1/4\,(\times2),1/8\,(\times4)\}$ for $AB$ and $\{5/8,1/8\,(\times3)\}$ for $AC$ and $BC$. The one-party spectra of $\phi$ are $(\frac{1}{2},\frac{1}{4},\frac{1}{4})$ for $A,B$ and $(\frac{1}{2},\frac{1}{2})$ for $C$. Equation~\eqref{eq:def} then gives
\begin{align}
\ell_{XY}(\Psi)&=\log_23-\tfrac43\simeq0.2516\quad(\text{all pairs}),\\
\ell_{AB}(\phi)&=\tfrac{1}{2},\\
\ell_{AC}(\phi)&=\ell_{BC}(\phi)=\tfrac58\log_25-1\simeq0.4512,\\
\ell_{ABC}(\Psi)&\simeq0.2516<\ell_{ABC}(\phi)\simeq0.4669.
\end{align}
Since every branch is locally equivalent to $\phi$, the defining inequality of Ref.~\cite{BMY26}, $\ell(\psi)\ge\sum_jp_j\ell(\psi_j)$, fails for a single trace-preserving operation on one party, precisely the class treated in their proof. Since every $\ell_{XY}$ increases, the failure does not come from the geometric mean; it is already present at the bipartite level. In particular, it persists for any combination of the $\ell_{XY}$ that is increasing in each factor.

\emph{Qubits.} Let $|e_j\rangle\coloneqq|0\rangle^{\otimes(j-1)}\otimes|1\rangle\otimes|0\rangle^{\otimes(n-j)}$ denote the $n$-qubit state with a single excitation at site $j$, and consider $\ket\psi=\sum_j\sqrt{w_j}\ket{e_j}$ with $w_j\ge0$, $\sum_jw_j=1$. A pair with weights $a,b$ has
\begin{equation}
\varrho_{XY}=(1-a-b)\ket{00}\bra{00}+\ket\chi\bra\chi,\quad
\ket\chi=\sqrt a\ket{10}+\sqrt b\ket{01},
\end{equation}
so that $\sqrt{\varrho_{XY}}=\sqrt{1-a-b}\,\ket{00}\bra{00}+\ket\chi\bra\chi/\sqrt{a+b}$ for $a+b>0$. In the ordering $00,01,10,11$, realignment gives
\begin{equation}
M=\begin{pmatrix}
\sqrt{1-a-b}&0&0&\frac{b}{\sqrt{a+b}}\\
0&0&\sqrt t&0\\
0&\sqrt t&0&0\\
\frac{a}{\sqrt{a+b}}&0&0&0
\end{pmatrix},\qquad t=\frac{ab}{a+b}.
\end{equation}
The two isolated entries give squared singular values $t,t$; the remaining $2\times2$ block has squared singular values with sum $1-2t$ and product $t^2$. With $s\in[0,\frac{1}{2}]$ defined by $s(1-s)=t$, the spectrum of $MM^\dagger$ is $\{(1-s)^2,s(1-s),s(1-s),s^2\}$. Hence $S_R(X{:}Y)=2H_2(s)$, with $H_2$ the binary entropy, and
\begin{equation}\label{eq:g}
\ell_{XY}=2\bigl[\min\{H_2(a),H_2(b)\}-H_2(s)\bigr]\equiv g(a,b).
\end{equation}
Now take $n=3,4,5$, $r=1/[2(n-1)]$, and
\begin{equation}
\ket{\psi_n}=\sqrt r\textstyle\sum_{j=1}^{n-1}\ket{e_j}+\ket{e_n}/\sqrt2.
\end{equation}
Site $n$ measures $K_+=\operatorname{diag}(1,\sqrt{2r})$ and $K_-=\sqrt{1-2r}\,\ket1\bra1$, with $K_+^\dagger{K}_++K_-^\dagger{K}_-=\mathbb{I}_2$. Outcome $+$ occurs with probability $nr$ and yields $\ket{W_n}=n^{-1/2}\sum_j\ket{e_j}$; outcome $-$ yields the product state $\ket{e_n}$, for which every $\ell_{XY}$ vanishes. Counting the $\binom{n-1}{2}$ pairs with weights $(r,r)$ and the $n-1$ pairs with weights $(r,\frac{1}{2})$, Eqs.~\eqref{eq:def} and~\eqref{eq:g} give
\begin{align}
\ell_n(\psi_n)&=g(r,r)^{(n-2)/n}\,g(r,\tfrac{1}{2})^{2/n},\\
\textstyle\sum_\pm p_\pm\ell_n(\psi_\pm)&=nr\,g(\tfrac{1}{n},\tfrac{1}{n}).
\end{align}
Table~\ref{tab:qubit} shows that the average output exceeds the input by more than $0.06$ for $n=3,4,5$.

\begin{table}[t]
\caption{Input and average output $L$ entropy for the single-excitation qubit measurement.\label{tab:qubit}}
\begin{ruledtabular}
\begin{tabular}{cccc}
$n$ & $r$ & $\ell_n(\psi_n)$ & $\sum_\pm p_\pm\ell_n(\psi_\pm)$\\
\hline
3 & $1/4$ & 0.19676 & 0.26143\\
4 & $1/6$ & 0.20208 & 0.28054\\
5 & $1/8$ & 0.19375 & 0.26740
\end{tabular}
\end{ruledtabular}
\end{table}

\emph{Origin of the error.} Immediately after Eq.~(16) of the Supplemental Material of Ref.~\cite{BMY26}, the proof states that a local operation on $C$ leaves $\ell_{AB}$ unchanged. This holds for the nonselective channel, which preserves $\varrho_{AB}=\sum_jp_j\varrho_{AB}^{(j)}$. Monotonicity on average, however, concerns the individual branches, and their proof requires
\begin{equation}
\textstyle\sum_jp_j\,\ell_{AB}\bigl(\varrho_{AB}^{(j)}\bigr)\le\ell_{AB}\bigl(\sum_jp_j\varrho_{AB}^{(j)}\bigr),
\end{equation}
which is precisely the concavity demanded by Eq.~(1) of that Supplemental Material and which $\ell_{AB}$ lacks: in the qutrit example the left side is $1/2$ and the right side is $0.2516$. For pairs containing the measured party, Eqs.~(12)--(13) of the Supplemental Material identify the canonical purification of $K\varrho K^\dagger/p$ with $(K\otimes\bar K)\ket{\sqrt{\varrho}}/p$, treating the nonorthogonal vectors $K\ket{\lambda_j}$ as eigenvectors; this obstruction was later acknowledged in Sec.~3.3 of Ref.~\cite{BMY26PTEP}. The actual canonical purification is $\ket{\sqrt{K\varrho K^\dagger}}/\sqrt p$, and in general $\sqrt{K\varrho K^\dagger}/\sqrt p\neq K\sqrt{\varrho}\,K^\dagger/p$, so the data-processing argument leading to Eq.~(14) does not apply.

Hence $L$ entropy is not an entanglement monotone, either as $\ell_n$ or through its bipartite factors $\ell_{XY}$, and the failure occurs already for qubits. The central claim of Ref.~\cite{BMY26}, that it is a genuine multipartite entanglement measure, does not hold. In particular, the ordering of states that it induces can contradict the LOCC ordering.

\paragraph*{Acknowledgments.}
The author acknowledges financial support from the European Union under ``ERC Advanced Grant TAtypic, Project No.~101142236''. The views and opinions expressed are, however, those of the author only and do not necessarily reflect those of the European Union or the European Research Council Executive Agency. Neither the European Union nor the granting authority can be held responsible for them.
\paragraph*{AI disclosure.}
GPT-6.1 Sol (OpenAI) assisted with editing, developing the single-excitation qubit construction, checking calculations, and implementing the accompanying Python verification script. The author developed the three-qutrit counterexample, directed the qubit extension, independently verified all results and the Python code, and takes full responsibility for this work.
\paragraph*{Data and code availability.}
No external datasets were used in this study. The Python script \texttt{verify\_L\_entropy.py}, which independently reproduces the numerical results from the definitions, is provided as an ancillary file.

\end{document}